\documentclass[sigconf,anonymous=false]{acmart}

\acmConference[Conference'17]{ACM Conference}{July 2017}{Washington, DC, USA}
\acmDOI{}
\renewcommand\footnotetextcopyrightpermission[1]{}

\usepackage{bbm}
\usepackage{balance}
\usepackage{multirow}
\usepackage{graphicx}
\usepackage{enumitem}
\usepackage{xcolor}

\usepackage{algorithm,algpseudocode}

\usepackage{bm}
\usepackage{color}
\usepackage{gensymb}
\usepackage{pifont}

\usepackage{xspace}
\usepackage{mathtools}
\usepackage{cleveref}
\newcommand{\squishlist}{
 \begin{list}{$\bullet$}
  { \setlength{\itemsep}{0pt}
     \setlength{\parsep}{3pt}
     \setlength{\topsep}{3pt}
     \setlength{\partopsep}{0pt}
     \setlength{\leftmargin}{1.5em}
     \setlength{\labelwidth}{1em}
     \setlength{\labelsep}{0.5em} } }

\newcommand{\squishlisttwo}{
 \begin{list}{$\bullet$}
  { \setlength{\itemsep}{0pt}
     \setlength{\parsep}{0pt}
    \setlength{\topsep}{0pt}
    \setlength{\partopsep}{0pt}
\setlength{\leftmargin}{2em}
\setlength{\labelwidth}{1.5em}
\setlength{\labelsep}{0.5em} } }

\newcommand{\squishend}{
\end{list}  }

\AtBeginDocument{\providecommand\BibTeX{{\normalfont B\kern-0.5em{\scshape i\kern-0.25em b}\kern-0.8em\TeX}}}

\newcommand{\eg}{\emph{e.g.}}
\newcommand{\ie}{\emph{i.e.}}

\begin{document}

\newcommand{\ours}{{PMFlow}\xspace}

\title{Personalized Flow Matching with Dual Preference Dynamics \\for Sequential Recommendation}

\author{Chengkai Liu}
\affiliation{
  \institution{Texas A\&M University}
  \city{College Station, Texas}
  \country{USA}}
\email{liuchengkai@tamu.edu}

\author{Jianling Wang}
\affiliation{
  \institution{Texas A\&M University}
  \city{College Station, Texas}
  \country{USA}}
\email{jwang713@tamu.edu}

\author{Kai Yin}
\affiliation{
  \institution{Texas A\&M University}
  \city{College Station, Texas}
  \country{USA}}
\email{kai_yin@tamu.edu}

\author{Lingfeng Shi}
\affiliation{
  \institution{Texas A\&M University}
  \city{College Station, Texas}
  \country{USA}}
\email{lingfengs111@tamu.edu}

\author{James Caverlee}
\affiliation{
  \institution{Texas A\&M University}
  \city{College Station, Texas}
  \country{USA}}
\email{caverlee@tamu.edu}

\begin{abstract}
Generative models have shown strong promise in sequential recommendation by casting next-item prediction as transporting a probability distribution toward the target item, offering richer expressiveness than discriminative recommenders.
However, most existing generative recommenders share two limitations. First, they start generation from random noise, discarding the rich context in the user's history. Second, they model diverse user behaviors with a single generative flow, entangling two conflicting preference dynamics: stable long-term preferences and volatile short-term interests.
We propose \textbf{\ours}, a \underline{P}ersonalized \underline{M}ulti-\underline{Flow} matching framework for sequential recommendation that addresses both issues. \ours initializes generation from a \textit{Personalized Prior} derived from the user's history, which shortens the flow trajectory, and models these dual preference dynamics with a \textit{Multi-Flow Architecture}: a Global Preference Flow for long-term taste and an Instant Interest Flow for immediate, context-driven transitions.
Fusing the two flows at inference balances historical consistency with immediate context.
Experiments on four benchmark datasets show that \ours consistently outperforms state-of-the-art discriminative, diffusion-based, and flow-based baselines.
\end{abstract}



\maketitle

\begin{figure}[t]
    \centering
    \includegraphics[width=\columnwidth]{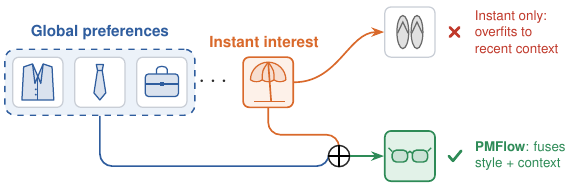}
    \caption{Existing recommenders often overfit to recent Instant Interests (beach umbrella $\to$ flip-flops). \ours fuses them with Global Preferences to recommend sunglasses, balancing immediate context with long-term style.}
    \label{fig:intro_example}
\end{figure}

\section{Introduction}

The core challenge of sequential recommendation is modeling \textit{user dynamics}: how interests evolve from past interactions to future intents.
The field has long relied on discriminative ranking: from RNN-based methods~\cite{hidasi2015session} to Transformer-based architectures such as SASRec~\cite{kang2018self} and BERT4Rec~\cite{sun2019bert4rec}, these approaches encode the user history into a dense vector and rank candidates against it.
While successful, compressing complex preferences into a single point in latent space makes it difficult to capture the uncertainty and diversity inherent in user behavior.

Generative models have emerged as a powerful alternative. By learning the underlying probability distribution of user interactions, models such as DiffuRec~\cite{li2023diffurec} and DreamRec~\cite{yang2024generate} treat recommendation as a conditional generation task. These diffusion-based methods~\cite{lin2024survey, ho2020denoising} construct target items by iteratively reversing a noising process, allowing them to capture richer distributions than their discriminative counterparts.

However, diffusion-based methods rely on Stochastic Differential Equations (SDEs)~\cite{song2020score}, which require many sampling steps to generate high-quality items and thus introduce sampling randomness and high inference latency. \textit{Flow Matching}~\cite{lipman2022flow, liu2022flow} offers a compelling solution to these efficiency bottlenecks while providing greater flexibility. By replacing the stochastic process of diffusion with deterministic Ordinary Differential Equations (ODEs)~\cite{chen2018neural}, flow matching learns a vector field that pushes samples along a \textbf{straight path} from the source distribution to the target. This ``straight-line'' property simplifies generation, enabling fewer sampling steps and more stable training.

Nevertheless, adapting flow matching to sequential recommendation~\cite{liu2025flow} faces a critical challenge: the \textbf{initialization of the flow}.
Most existing flow- and diffusion-based recommenders start from an uninformative prior, typically a standard Gaussian distribution.
Unlike image generation~\cite{liu2022flow}, where the canvas starts blank, recommendation is grounded in rich historical context~\cite{adomavicius2010context, cui2024context}: the destination (the target item) is inherently correlated with the source (the user's history).
Mapping semantically void noise to a specific target item discards this correlation and forces the model to learn an unnecessarily long trajectory.
Fortunately, a key advantage of flow matching is its flexibility in choosing the source distribution.
We therefore initiate generation from a \textbf{Personalized Prior}, derived explicitly from the user's own history, which bridges the gap between source and target and shortens the generative trajectory.

Even with a better initialization, a single generative flow cannot capture the full spectrum of user intent.
User behavior is rarely monolithic; it is driven by \textbf{multiple latent dynamics} that pull interests in different directions.
While our framework generalizes to various user aspects, we focus on the interplay between \textit{historical consistency} and \textit{immediate context}, a fundamental tension in sequential recommendation~\cite{zheng2022disentangling, sun2020go}.
We characterize it as \textbf{dual preference dynamics}: \textbf{Global Preferences} and \textbf{Instant Interests}. As shown in Figure~\ref{fig:intro_example}, global preferences reflect the user's stable, long-term taste (\eg, a consistent preference for business attire), while instant interests reflect short-term needs triggered by recent context (\eg, vacation accessories for a sudden trip).
Existing flow-based recommenders, such as FMRec~\cite{liu2025flow} and FlowRec~\cite{li2025preference}, compress both signals into a single flow governed by one vector field. This entangles the two dynamics, and the model struggles to balance long-term stability with short-term plasticity: its recommendations either drift from the user's core profile or miss sudden shifts in interest.

To address these challenges, we propose \textbf{\ours}, a flow matching framework for sequential recommendation that integrates a personalized prior with a multi-flow generative architecture.
First, instead of Gaussian noise, \ours initializes generation from a Personalized Prior constructed from the user's encoded history.
Second, \ours decouples generation into two independent flows:
(1) a \textbf{Global Preference Flow} that models the user's stable, long-term intent, and
(2) an \textbf{Instant Interest Flow} that captures short-term transitions driven by recent interactions.
Fusing the predictions of the two specialized flows lets \ours disentangle the dominant long-term and short-term signals.
Our contributions are as follows:
\begin{itemize}[leftmargin=*,noitemsep,topsep=1.5pt]
    \item We identify the limitation of uninformative priors in generative recommenders and introduce a \textbf{Personalized Prior} that initializes the flow from user history instead of random noise, which shortens the generative path and simplifies learning the vector field.
    \item We design a \textbf{Multi-Flow Architecture} that addresses the entanglement of user interests in single-flow models by explicitly decoupling dual preference dynamics into a Global Preference Flow and an Instant Interest Flow, balancing long-term stability with short-term dynamics.
    \item Extensive experiments on four benchmark datasets show that \ours consistently outperforms state-of-the-art baselines, including diffusion- and flow-based recommenders, with further analyses on item popularity, sequence length, and flow fusion.
\end{itemize}

\section{Preliminaries}

\subsection{Problem Formulation}
We denote the set of users as $\mathcal{U} = \{u_1, u_2, \dots, u_{|\mathcal{U}|}\}$ and the set of items as $\mathcal{I} = \{i_1, i_2, \dots, i_{|\mathcal{I}|}\}$. Each user $u \in \mathcal{U}$ has a chronological interaction sequence $S_u = [i_1, i_2, \dots, i_{n}]$, where $i_m \in \mathcal{I}$ is the $m$-th interacted item and $n$ is the sequence length.
Given $S_u$, sequential recommendation aims to predict the next item $i_{n+1}$ the user will interact with, \ie, to learn $P(i_{n+1} \mid S_u)$ for ranking the candidate items in $\mathcal{I}$.

\subsection{Flow Matching}
Flow matching~\cite{lipman2022flow, liu2022flow} is a generative framework that transforms a simple source distribution $p_0$ (\eg, a standard Gaussian) into a complex target distribution $p_1$ (\eg, the distribution of item embeddings that characterizes user preferences). Unlike diffusion models~\cite{ho2020denoising} that rely on stochastic sampling, flow matching learns a deterministic probability path governed by an ODE~\cite{chen2018neural}:
\begin{equation}
    \frac{\mathrm d \psi_t(x)}{\mathrm d t} = v_t(\psi_t(x)), \quad \psi_0(x) = x_0 \sim p_0,
\end{equation}
where $t \in [0, 1]$ is the time step and $v_t(\cdot)$ is the vector field that defines the direction of the flow at time $t$. A neural network $v_\theta$ is trained to approximate this vector field.

To train the model, we adopt the Conditional Flow Matching (CFM) objective~\cite{lipman2022flow}. The probability path $x_t$ interpolates between a source sample $x_0$ and a target sample $x_1$ (the ground-truth item embedding). A standard choice is the linear (rectified) path $x_t = (1-t)x_0 + t x_1$~\cite{liu2022flow}, whose target vector field is constant along the trajectory:
\begin{equation}
    u_t(x \mid x_0, x_1) = \frac{\mathrm d x_t}{\mathrm d t} = x_1 - x_0.
\end{equation}
The model is trained by regressing this target vector field:
\begin{equation}
    \mathcal{L}_{\mathrm{CFM}}(\theta) = \mathbb{E}_{t, x_0, x_1} \left[ \| v_\theta(t, x_t \mid z) - (x_1 - x_0) \|^2 \right],
\end{equation}
where $z$ denotes conditional information (\eg, the user history).

In sequential recommendation, flow matching generates the embedding of the next item: the target $x_1$ is the embedding of the item the user actually interacts with, and the condition $z$ is a user representation $h_u$ encoded from $S_u$. During training, the model regresses the vector field that pushes source samples toward the target item embedding. During inference, an initial vector $x_0$ is sampled from $p_0$, the ODE is solved with the learned vector field $v_\theta(t, x \mid h_u)$ to obtain the predicted embedding $\hat{e}_{n+1}$, and the most similar items in $\mathcal{I}$ are retrieved as recommendations.

\begin{figure*}[t]
    \centering
    \includegraphics[width=\textwidth]{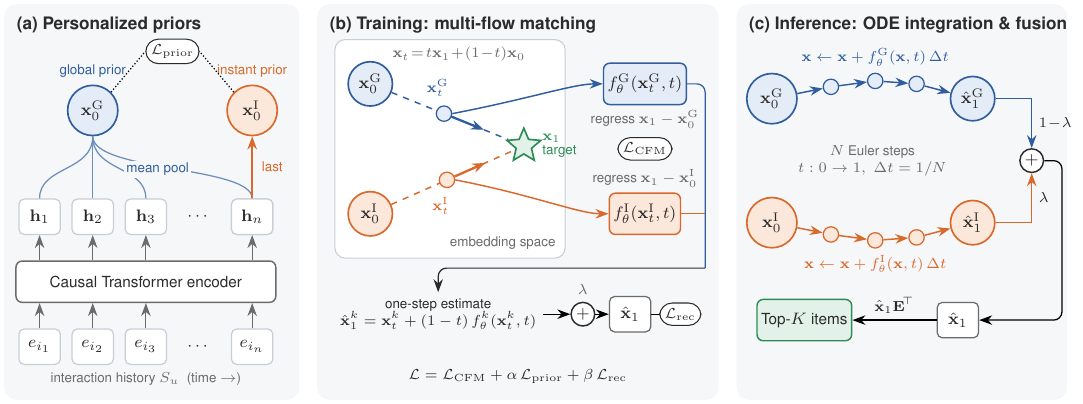}
    \caption{The overall framework of \ours.
    (a) A sequence encoder derives two personalized priors from the user history, replacing random noise: $\mathbf{x}_0^\mathrm{G}$ (mean-pooled) and $\mathbf{x}_0^\mathrm{I}$ (last state).
    (b) During training, the two flows learn decoupled vector fields supervised by the flow matching loss, and their one-step estimates are fused and supervised by the recommendation loss.
    (c) During inference, each flow solves its ODE from its prior, and the Global and Instant flows are fused for recommendation.}
    \label{fig:framework}
\end{figure*}

\section{Methodology}

In this section, we present \ours, a personalized multi-flow framework that decouples dual preference dynamics for sequential recommendation.
Most existing generative recommenders start from a standard Gaussian distribution and rely on a single diffusion or flow process.
We argue that this design has two fundamental limitations.
First, it ignores the strong dependence between a user's interaction history and the next item, leading to unnecessarily long generation trajectories.
Second, it entangles conflicting user intents, namely stable long-term preferences and rapidly changing short-term interests.
These limitations motivate the following research questions:
\begin{itemize}[leftmargin=*,noitemsep,topsep=1.5pt]
    \item \textbf{RQ1}: How can we derive a personalized prior from user history to replace generic Gaussian noise?
    \item \textbf{RQ2}: How can we design a multi-flow architecture that decouples global preferences from instant interests?
    \item \textbf{RQ3}: How can we fuse the decoupled flows to produce accurate next-item recommendations?
\end{itemize}

\subsection{Overall Framework of \ours}
As illustrated in Figure~\ref{fig:framework}, \ours models sequential recommendation as a conditional generative process with Continuous Normalizing Flows (CNFs).
Unlike diffusion models that rely on stochastic sampling, \ours builds a deterministic path from a source distribution to the target item embedding.
The core innovation lies in how we define the source and the path.
First, instead of starting from uninformative Gaussian noise, each flow starts from a \textbf{Personalized Prior} derived from the user's history.
Second, rather than forcing a single vector field to learn all dynamics, a \textbf{Multi-Flow Architecture} separates generation into two independent streams:
\begin{itemize}[leftmargin=*,noitemsep,topsep=1.5pt]
    \item a \textbf{Global Preference Flow} that captures stable, long-term intent from the user's entire interaction history; and
    \item an \textbf{Instant Interest Flow} that captures immediate, short-term transitions from the most recent interactions.
\end{itemize}
The model is trained to regress the vector fields that transport samples from these behavior-dependent priors to the target item embedding $\mathbf{x}_1$. At inference, the predictions of the two flows are fused to balance historical consistency with immediate context.

\subsection{Sequence Representation Encoding}
To construct the personalized priors, we first encode the user's interaction history with a standard Transformer~\cite{vaswani2017attention, li2023diffurec}.
Given $S_u = [i_1, i_2, \dots, i_n]$, the input is the sum of item embeddings $\mathbf{E} \in \mathbb{R}^{|\mathcal{I}| \times d}$ and learnable positional embeddings $\mathbf{P} \in \mathbb{R}^{n \times d}$:
\begin{equation}
    \mathbf{H}^{(0)} = \mathbf{E}_{[S_u]} + \mathbf{P}.
\end{equation}
$\mathbf{H}^{(0)}$ is processed by $L$ Transformer layers with causal masking, so that position $m$ only attends to positions $1, \dots, m$, yielding hidden states $\mathbf{H}^{(L)} = [\mathbf{h}_1, \dots, \mathbf{h}_n]$.

\subsection{Personalized Prior (RQ1)}
A critical design choice in generative recommendation is the prior distribution $p_0$.
Standard approaches assume a Gaussian prior $p_0 = \mathcal{N}(\mathbf{0}, \mathbf{I})$.
In sequential recommendation, however, the destination of the flow (the next-item preference) is strongly correlated with its source (the user's history).
Starting from pure noise ignores this correlation and forces the model to learn a complex trajectory from a random state to a meaningful item.

We therefore propose a learnable \textbf{Personalized Prior}, defining the starting state $\mathbf{x}_0$ as a learned representation derived directly from the user's history.
The flow then no longer needs to generate an item from scratch; it only learns the residual transformation from the user's current state to their future state.
Each user thus induces their own starting state, and the prior $p_0$ is the distribution of these history-derived states across users.
From the encoded sequence $\mathbf{H}^{(L)}$, we construct two distinct priors, one for each flow.

\vspace{3pt}
\noindent \textbf{Global Personalized Prior.}
To capture the user's stable, global intent, we mean-pool the hidden states over the valid positions of the sequence, summarizing the user's general taste:
\begin{equation}
    \mathbf{x}_0^\mathrm{G} = \frac{1}{n} \sum_{m=1}^{n} \mathbf{h}_m.
\end{equation}
This state represents the centroid of the user's historical preferences in the latent space.

\vspace{3pt}
\noindent \textbf{Instant Personalized Prior.}
To capture the user's immediate dynamics, we use the hidden state at the last time step:
\begin{equation}
    \mathbf{x}_0^\mathrm{I} = \mathbf{h}_n.
\end{equation}
This state represents the user's most recent interest and the immediate context for the next interaction.

\vspace{3pt}
\noindent \textbf{Prior Classification Loss ($\mathcal{L}_\mathrm{prior}$).}
To ensure that the personalized priors carry predictive information rather than being arbitrary vectors, we apply a cross-entropy loss directly to them, projecting each $\mathbf{x}_0^k$ onto the item space and maximizing the likelihood of the target item $i_{n+1}$:
\begin{equation}
	\label{eq:prior}
    \mathcal{L}_\mathrm{prior} = - \sum_{k \in \{\mathrm{G}, \mathrm{I}\}} \log \frac{\exp(\mathbf{x}_0^{k} \cdot \mathbf{e}_{i_{n+1}}^\top)}{\sum_{j \in \mathcal{I}} \exp(\mathbf{x}_0^{k} \cdot \mathbf{e}_j^\top)}.
\end{equation}

\subsection{Multi-Flow Matching Architecture (RQ2)}
With the personalized priors established, we learn conditional flows that transport each prior $\mathbf{x}_0$ to the target item embedding $\mathbf{x}_1 = \mathbf{e}_{i_{n+1}}$.

\vspace{3pt}
\noindent \textbf{Linear Flow Interpolation.}
Flow matching~\cite{lipman2022flow} trains CNFs with a regression objective.
A CNF models the evolution of a sample $\mathbf{x}_t$ from $t=0$ to $t=1$ through an ODE:
\begin{equation}
    \frac{\mathrm{d}\mathbf{x}_t}{\mathrm{d}t} = v_t(\mathbf{x}_t), \quad \mathbf{x}_0 \sim p_0(\mathbf{x}),
\end{equation}
where the vector field $v_t$ transports the prior $p_0$ to the target distribution $p_1$, \ie, the user's next-item preference.
In \ours, we construct the probability path by linear interpolation between the source sample $\mathbf{x}_0$ and the target sample $\mathbf{x}_1$:
\begin{equation}
    \mathbf{x}_t = t \mathbf{x}_1 + (1 - t) \mathbf{x}_0.
\end{equation}
Differentiating with respect to $t$ gives the target vector field, a constant vector pointing directly from the source to the destination:
\begin{equation}
    u_t(\mathbf{x}_t \mid \mathbf{x}_0, \mathbf{x}_1) = \frac{\mathrm{d}}{\mathrm{d}t}\big(t \mathbf{x}_1 + (1 - t) \mathbf{x}_0\big) = \mathbf{x}_1 - \mathbf{x}_0.
\end{equation}
The resulting ground-truth trajectories are straight lines~\cite{liu2022flow}, which are easy for a multi-layer perceptron (MLP)-based flow model to approximate and require few steps to solve numerically at inference.

\vspace{3pt}
\noindent \textbf{Decoupled Vector Field Estimation.}
To decouple global preferences from instant interests, we propose a \textbf{Multi-Flow Architecture}.
Both flows share the same target $\mathbf{x}_1$ (the ground-truth next item) but originate from different priors, and therefore traverse different trajectories in the latent space.
We use two independent MLPs, $f_\theta^\mathrm{G}$ and $f_\theta^\mathrm{I}$, to approximate the vector fields $v^\mathrm{G}$ and $v^\mathrm{I}$:
\begin{itemize}[leftmargin=*,noitemsep,topsep=1.5pt]
    \item \textbf{Global Preference Flow:} $f_\theta^\mathrm{G}(\mathbf{x}_t, t)$ learns to transport the mean-pooled history $\mathbf{x}_0^\mathrm{G}$ to the target item, capturing long-term stability.
    \item \textbf{Instant Interest Flow:} $f_\theta^\mathrm{I}(\mathbf{x}_t, t)$ learns to transport the last-step state $\mathbf{x}_0^\mathrm{I}$ to the target item, capturing immediate transitions.
\end{itemize}

\vspace{3pt}
\noindent \textbf{Conditional Flow Matching Loss ($\mathcal L_\mathrm{CFM}$).}
Each flow minimizes the mean squared error between its predicted and target vector fields:
\begin{equation}
	\label{eq:cfm}
    \mathcal{L}_\mathrm{CFM} = \sum_{k \in \{\mathrm{G}, \mathrm{I}\}} \mathbb{E}_{t, \mathbf{x}_0, \mathbf{x}_1} \left[ \| f_\theta^k(\mathbf{x}_t^k, t) - (\mathbf{x}_1 - \mathbf{x}_0^k) \|_2^2 \right],
\end{equation}
where $t \sim \mathcal{U}[0, 1]$ is sampled uniformly during training.

\subsection{Flow Fusion and Prediction (RQ3)}
The two flows provide complementary views of the user's preference:
the Instant Interest Flow captures specific transition patterns (\eg, buying accessories right after a phone), while the Global Preference Flow captures broader consistency with the user's taste.
To combine them, we fuse the terminal states of the two flows, $\hat{\mathbf{x}}_1^\mathrm{I}$ and $\hat{\mathbf{x}}_1^\mathrm{G}$, into the final predicted embedding:
\begin{equation}
	\label{eq:fusion}
    \hat{\mathbf{x}}_1 = \lambda \hat{\mathbf{x}}_1^\mathrm{I} + (1 - \lambda) \hat{\mathbf{x}}_1^\mathrm{G},
\end{equation}
where $\lambda \in [0,1]$ is a scalar hyperparameter.
We typically set $\lambda > 0.5$ to prioritize immediate interests, as sequential recommendation is often dominated by recent context, while the global preferences act as a stabilizing regularizer.

\subsection{Training}
We train \ours end-to-end with a multi-task objective.
In addition to the flow matching loss (Equation~\ref{eq:cfm}), we use the prior loss (Equation~\ref{eq:prior}) and a recommendation loss (Equation~\ref{eq:rec}) to enforce semantic consistency.

\vspace{3pt}
\noindent \textbf{Recommendation Loss ($\mathcal{L}_{\mathrm{rec}}$).}
To align the generated embeddings with the ranking objective, we follow previous generative recommenders~\cite{li2023diffurec, li2025preference, ye2025gaussian} and add a recommendation loss.
Since solving the ODE at every training step is costly, we estimate each terminal state in one step from the sampled interpolant,
\begin{equation}
	\label{eq:onestep}
    \hat{\mathbf{x}}_1^k = \mathbf{x}_t^k + (1-t)\, f_\theta^k(\mathbf{x}_t^k, t), \quad k \in \{\mathrm{G}, \mathrm{I}\},
\end{equation}
fuse the estimates via Equation~\ref{eq:fusion}, and apply a cross-entropy loss to the fused prediction $\hat{\mathbf{x}}_1$:
\begin{equation}
	\label{eq:rec}
    \mathcal{L}_{\mathrm{rec}} = - \log \frac{\exp(\hat{\mathbf{x}}_1 \cdot \mathbf{e}_{i_{n+1}}^\top)}{\sum_{j \in \mathcal{I}} \exp(\hat{\mathbf{x}}_1 \cdot \mathbf{e}_j^\top)}.
\end{equation}
The final objective is a weighted sum:
\begin{equation}
    \mathcal{L} = \mathcal{L}_\mathrm{CFM} + \alpha \mathcal{L}_\mathrm{prior} + \beta \mathcal{L}_\mathrm{rec}.
\end{equation}
Algorithm~\ref{algo:training} summarizes the training procedure.

\begin{algorithm}[h]
    \caption{Training \ours}
    \label{algo:training}
    \begin{algorithmic}[1]
        \Require Interaction sequences $S$, item embeddings $\mathbf{E}$, initialized parameters $\theta$
        \Repeat
            \State Sample a batch of sequences $S_u$ and target items $i_{n+1}$
            \State Encode $S_u$ to obtain hidden states $\mathbf{H}$
            \State Set personalized priors $\mathbf{x}_0^\mathrm{G} \leftarrow \text{Mean}(\mathbf{H})$, $\mathbf{x}_0^\mathrm{I} \leftarrow \mathbf{h}_n$
            \State Set target $\mathbf{x}_1 \leftarrow \mathbf{e}_{i_{n+1}}$
            \State Compute $\mathcal{L}_\mathrm{prior}$ from $\mathbf{x}_0^\mathrm{G}, \mathbf{x}_0^\mathrm{I}$ \Comment{Eq.~\ref{eq:prior}}
            \State Sample time step $t \sim \mathcal{U}[0, 1]$
            \State Interpolate $\mathbf{x}_t^{k} = t \mathbf{x}_1 + (1-t) \mathbf{x}_0^{k}$ for $k \in \{\mathrm{G}, \mathrm{I}\}$
            \State Predict vector fields with $f_\theta^\mathrm{G}$ and $f_\theta^\mathrm{I}$; compute $\mathcal{L}_\mathrm{CFM}$ \Comment{Eq.~\ref{eq:cfm}}
            \State Estimate $\hat{\mathbf{x}}_1^\mathrm{G}, \hat{\mathbf{x}}_1^\mathrm{I}$ in one step \Comment{Eq.~\ref{eq:onestep}}
            \State Fuse $\hat{\mathbf{x}}_1 = \lambda \hat{\mathbf{x}}_1^\mathrm{I} + (1-\lambda)\hat{\mathbf{x}}_1^\mathrm{G}$; compute $\mathcal{L}_\mathrm{rec}$ \Comment{Eq.~\ref{eq:rec}}
            \State Update $\theta$ to minimize $\mathcal{L} = \mathcal{L}_\mathrm{CFM}+ \alpha \mathcal{L}_\mathrm{prior} + \beta\mathcal{L}_\mathrm{rec}$
        \Until{converged}
    \end{algorithmic}
\end{algorithm}

\subsection{Inference}
At inference, \ours generates the next-item embedding by solving the ODEs defined by the learned flow models $f_\theta^\mathrm{G}$ and $f_\theta^\mathrm{I}$.
Starting from the personalized priors $\mathbf{x}_0^\mathrm{G}$ and $\mathbf{x}_0^\mathrm{I}$, we integrate each vector field from $t=0$ to $t=1$ with the Euler method using $N$ steps of size $\Delta t = 1/N$:
\begin{equation}
    \mathbf{x}_{t_{j+1}} = \mathbf{x}_{t_j} + f_\theta(\mathbf{x}_{t_j}, t_j) \cdot \Delta t.
\end{equation}
After $N$ steps, we fuse the terminal states with $\lambda$ and score all items by the dot product with the item embedding matrix $\mathbf{E}$, returning the highest-scoring items as the top-$K$ recommendations (Algorithm~\ref{algo:inference}).

\begin{algorithm}[h]
    \caption{Inference with \ours}
    \label{algo:inference}
    \begin{algorithmic}[1]
        \Require User interaction sequence $S_u$, trained flow models $f_\theta^\mathrm{G}$ and $f_\theta^\mathrm{I}$, number of sampling steps $N$
        \State Encode $S_u$ to obtain $\mathbf{x}_0^\mathrm{G}, \mathbf{x}_0^\mathrm{I}$
        \State Initialize $\mathbf{x}^\mathrm{G} \leftarrow \mathbf{x}_0^\mathrm{G}, \quad \mathbf{x}^\mathrm{I} \leftarrow \mathbf{x}_0^\mathrm{I}$
        \State Set step size $\Delta t \leftarrow 1/N$
        \For{$j = 0$ to $N-1$}
            \State $t \leftarrow j/N$
            \State $\mathbf{x}^\mathrm{G} \leftarrow \mathbf{x}^\mathrm{G} + f_\theta^\mathrm{G}(\mathbf{x}^\mathrm{G}, t) \cdot \Delta t$
            \State $\mathbf{x}^\mathrm{I} \leftarrow \mathbf{x}^\mathrm{I} + f_\theta^\mathrm{I}(\mathbf{x}^\mathrm{I}, t) \cdot \Delta t$
        \EndFor
        \State Fuse outputs: $\hat{\mathbf{x}}_1 \leftarrow \lambda \mathbf{x}^\mathrm{I} + (1-\lambda) \mathbf{x}^\mathrm{G}$
        \State Compute scores $\mathbf{s} = \hat{\mathbf{x}}_1 \mathbf{E}^\top$
        \Ensure Top-$K$ items ranked by $\mathbf{s}$
    \end{algorithmic}
\end{algorithm}

\begin{table*}[t]
    \centering
    \caption{Performance comparison on four datasets (\%). The best results are in bold, and the second-best results (best baselines) are underlined. ``Improv.'' is the relative improvement of \ours over the best baseline. $^*$ denotes a statistically significant improvement over the best baseline ($p < 0.05$).}
    \label{tab:overall_performance}
    \resizebox{0.95\textwidth}{!}{\begin{tabular}{llccccccccc}
        \toprule
        \textbf{Dataset} & \textbf{Metric} & \textbf{GRU4Rec} & \textbf{SASRec} & \textbf{BERT4Rec} & \textbf{DiffuRec} & \textbf{DreamRec} & \textbf{FlowRec} & \textbf{FMRec} & \textbf{\ours} & \textbf{Improv.} \\
        \midrule
        \multirow{6}{*}{\textbf{Beauty}}
        & HR@5    & 1.0112 & 3.2688 & 2.1326 & 5.3943 & 4.9833 & \underline{5.8586} & 5.8373 & \textbf{5.9842}$^*$ & 2.14\% \\
        & HR@10   & 1.9370 & 6.2648 & 3.7160 & 7.8374 & 6.9821 & 8.2380 & \underline{8.2693} & \textbf{8.5521}$^*$ & 3.42\% \\
        & HR@20   & 3.8531 & 8.9791 & 5.7922 & 10.9358 & 9.4531 & 11.5903 & \underline{11.6260} & \textbf{11.8431}$^*$ & 1.87\% \\
        & NDCG@5  & 0.6084 & 2.3989 & 1.3207 & 3.9153 & 3.2507 & 4.1554 & \underline{4.1631} & \textbf{4.2705}$^*$ & 2.58\% \\
        & NDCG@10 & 0.9029 & 3.2305 & 1.8291 & 4.6971 & 3.9769 & 4.9178 & \underline{4.9461} & \textbf{5.1123}$^*$ & 3.36\% \\
        & NDCG@20 & 1.3804 & 3.6563 & 2.3541 & 5.4784 & 4.9860 & 5.7856 & \underline{5.7876} & \textbf{5.9455}$^*$ & 2.73\% \\
        \midrule
        \multirow{6}{*}{\textbf{Steam}}
        & HR@5    & 3.0124 & 4.7428 & 4.7391 & 6.0073 & 5.1267 & 6.4218 & \underline{6.5254} & \textbf{6.7121}$^*$ & 2.86\% \\
        & HR@10   & 5.4257 & 8.3763 & 7.9448 & 9.8437 & 8.9875 & 10.3842 & \underline{10.5908} & \textbf{10.7412}$^*$ & 1.42\% \\
        & HR@20   & 9.2319 & 13.6060 & 12.7322 & 15.3817 & 15.0871 & 16.2134 & \underline{16.4669} & \textbf{16.9814}$^*$ & 3.12\% \\
        & NDCG@5  & 1.8293 & 2.8842 & 2.9708 & 3.8109 & 3.1507 & 4.0531 & \underline{4.1878} & \textbf{4.3506}$^*$ & 3.89\% \\
        & NDCG@10 & 2.6033 & 4.0489 & 4.0002 & 5.0429 & 4.6416 & 5.3217 & \underline{5.4925} & \textbf{5.6214}$^*$ & 2.35\% \\
        & NDCG@20 & 3.5572 & 5.3630 & 5.2027 & 6.4340 & 5.9701 & 6.8124 & \underline{6.9689} & \textbf{7.1002}$^*$ & 1.88\% \\
        \midrule
        \multirow{6}{*}{\textbf{Yelp}}
        & HR@5    & 2.4560 & 2.8389 & 2.2465 & 3.0390 & 1.7486 & 3.2217 & \underline{3.3084} & \textbf{3.4115}$^*$ & 3.12\% \\
        & HR@10   & 4.2335 & 4.8569 & 4.0581 & 5.0750 & 1.9362 & 5.2814 & \underline{5.4421} & \textbf{5.5233}$^*$ & 1.49\% \\
        & HR@20   & 7.4952 & 8.2656 & 7.0433 & 8.5447 & 3.5873 & 8.8741 & \underline{9.0631} & \textbf{9.2218}$^*$ & 1.75\% \\
        & NDCG@5  & 1.5588 & 1.8301 & 1.4027 & 1.9868 & 1.1740 & 2.0418 & \underline{2.1174} & \textbf{2.1624}$^*$ & 2.13\% \\
        & NDCG@10 & 2.1269 & 2.5466 & 1.9732 & 2.6352 & 1.5268 & 2.6934 & \underline{2.7855} & \textbf{2.8711}$^*$ & 3.07\% \\
        & NDCG@20 & 2.9431 & 3.3144 & 2.7233 & 3.4395 & 2.3641 & 3.5217 & \underline{3.6180} & \textbf{3.7503}$^*$ & 3.66\% \\
        \midrule
        \multirow{6}{*}{\textbf{ML-1M}}
        & HR@5    & 5.1139 & 9.3812 & 13.6393 & 15.1927 & 13.5872 & \underline{15.7712} & 15.4231 & \textbf{15.9845}$^*$ & 1.35\% \\
        & HR@10   & 10.1664 & 16.8941 & 20.5675 & 23.1279 & 19.3854 & \underline{23.8542} & 23.4105 & \textbf{24.1206}$^*$ & 1.12\% \\
        & HR@20   & 18.6996 & 28.3180 & 29.9479 & 32.2381 & 29.9572 & \underline{33.1284} & 32.7456 & \textbf{33.4571}$^*$ & 0.99\% \\
        & NDCG@5  & 3.0529 & 5.3165 & 8.8922 & 10.1211 & 9.9675 & \underline{10.5843} & 10.3245 & \textbf{10.7431}$^*$ & 1.50\% \\
        & NDCG@10 & 4.6754 & 7.7277 & 11.1251 & 13.3184 & 12.2381 & \underline{13.8421} & 13.5678 & \textbf{14.0512}$^*$ & 1.51\% \\
        & NDCG@20 & 6.8228 & 10.5946 & 13.4763 & 15.2831 & 13.9835 & \underline{15.9234} & 15.5892 & \textbf{16.1247}$^*$ & 1.26\% \\
        \bottomrule
    \end{tabular}}
\end{table*}

\section{Experiments}

\subsection{Experimental Settings}

\vspace{3pt}
\noindent \textbf{Datasets.}
We evaluate on four benchmark datasets widely used in sequential recommendation: \textbf{Amazon Beauty}~\cite{mcauley2015image}, \textbf{Steam}~\cite{kang2018self}, \textbf{Yelp}, and \textbf{MovieLens-1M}~\cite{harper2015movielens}. They vary considerably in domain, scale, sparsity, and sequence length, allowing us to test robustness across settings. Their statistics are summarized in Table~\ref{tab:dataset}.
\begin{itemize}[leftmargin=*,noitemsep,topsep=1.5pt]
    \item \textbf{Amazon Beauty} contains user reviews and ratings from the Beauty category of the Amazon e-commerce platform.
    \item \textbf{Steam} contains user behaviors on the Steam video game platform and has the largest numbers of users and interactions.
    \item \textbf{Yelp} is a sparse business recommendation dataset of user reviews and check-ins with the largest item catalog.
    \item \textbf{MovieLens-1M} is a widely used movie dataset that is much denser than the others and has far longer sequences.
\end{itemize}
Following standard preprocessing, we filter out users and items with fewer than five interactions. We adopt leave-one-out splitting: for each user, the last interaction is used for testing, the second-to-last for validation, and the rest for training.

\begin{table}[t]
  \centering
  \caption{Statistics of the experimented datasets.}
  \label{tab:dataset}
  \resizebox{\columnwidth}{!}{\begin{tabular}{lccccc}
    \toprule
    \textbf{Dataset} & \textbf{\# Users} & \textbf{\# Items} & \textbf{\# Interactions} & \textbf{Avg. Length} & \textbf{Sparsity} \\
    \midrule
    Beauty & 22,363 & 12,101 & 198,502 & 6.88 & 99.93\% \\
    Steam & 281,428 & 13,044 & 3,488,885 & 10.40 & 99.90\% \\
    Yelp & 100,567 & 59,979 & 2,806,068 & 25.90 & 99.95\% \\
    MovieLens-1M & 6,040 & 3,416 & 999,611 & 163.50 & 95.16\% \\
  \bottomrule
\end{tabular}}
\end{table}

\vspace{3pt}
\noindent \textbf{Baselines.}
We compare \ours with representative baselines ranging from classic sequential models to recent diffusion- and flow-based generative recommenders.
\begin{itemize}[leftmargin=*,noitemsep,topsep=1.5pt]
    \item \textbf{GRU4Rec}~\cite{hidasi2015session}: a GRU-based sequential recommender that captures short-term user dynamics.
    \item \textbf{SASRec}~\cite{kang2018self}: a unidirectional Transformer that models behavior sequences with self-attention.
    \item \textbf{BERT4Rec}~\cite{sun2019bert4rec}: a bidirectional Transformer trained with masked item prediction.
    \item \textbf{DiffuRec}~\cite{li2023diffurec}: a diffusion-based model that represents items and user interests as distributions to capture multiple latent aspects and uncertainty.
    \item \textbf{DreamRec}~\cite{yang2024generate}: a diffusion-based model that generates oracle items guided by historical sequence representations via classifier-free guidance~\cite{ho2022classifier}.
    \item \textbf{FlowRec}~\cite{li2025preference}: a flow-based model that learns preference trajectories from a behavior-based prior to the target item embedding.
    \item \textbf{FMRec}~\cite{liu2025flow}: a flow matching model with straight flow trajectories and deterministic ODE sampling.
\end{itemize}

\vspace{3pt}
\noindent \textbf{Evaluation Metrics.}
We report two standard top-$k$ metrics for $k \in \{5, 10, 20\}$: Hit Rate (HR@$k$) and Normalized Discounted Cumulative Gain (NDCG@$k$). HR@$k$ measures the fraction of test cases whose target item appears in the top-$k$ list, while NDCG@$k$ further rewards hits at higher ranks.

\vspace{3pt}
\noindent \textbf{Implementation Details.}
For a fair comparison, we follow the settings of previous work~\cite{li2023diffurec, li2025preference, liu2025flow}.
We use the Adam optimizer~\cite{kingma2014adam} with a learning rate of 0.001, Xavier initialization~\cite{glorot2010understanding} for the Transformer parameters, and 4 Transformer blocks.
The dropout~\cite{srivastava2014dropout} rates on the Transformer blocks and the item embeddings are fixed to 0.1 and 0.3, respectively, across all datasets.
The embedding dimension is 128 and the batch size is 1024 for all datasets. The maximum sequence length is 200 for MovieLens-1M and 50 for the other datasets.
The loss weights $\alpha$ and $\beta$ are tuned from $\{0.05, 0.1, 0.2, 0.3, 0.5\}$ and $\{0.1, 0.2, 0.3, 0.4, 0.5\}$, respectively.
At inference, we use 10 sampling steps, which suffice for \ours to reach its best performance. All experiments are run on a single NVIDIA RTX 5000 Ada GPU.

\subsection{Overall Performance}

Table~\ref{tab:overall_performance} reports the overall performance of \ours and the baselines on four datasets. We highlight three observations:
\begin{itemize}[leftmargin=*,topsep=1.5pt]
    \item \textbf{Generative models outperform traditional discriminative models.}
    Generative methods (\eg, DiffuRec, FlowRec, and \ours) generally outperform traditional sequential models such as SASRec and BERT4Rec. This suggests that modeling the probability distribution of user interactions is more effective than mapping the history to a single point in latent space, as it better captures the uncertainty and diversity of user behavior.

    \item \textbf{Flow matching models show advantages over diffusion models.}
    Flow-based methods (FlowRec, FMRec, and \ours) tend to outperform diffusion-based methods (DiffuRec and DreamRec). We attribute this to the deterministic, straight paths that flow matching constructs via ODEs, which are easier to learn than the stochastic, curved paths of diffusion and lead to more stable and accurate generation of target item embeddings.

    \item \textbf{\ours consistently achieves state-of-the-art performance.}
    \ours outperforms all baselines on every dataset and metric, with statistically significant improvements of up to 3.89\%. This validates both core contributions. First, the Personalized Prior lets generation start from a state that carries rich historical context rather than uninformative noise, simplifying learning. Second, the Multi-Flow Architecture decouples the dual preference dynamics: by handling stable long-term tastes and short-term needs separately, \ours avoids entangling conflicting signals. Notably, \ours also outperforms FlowRec, which already starts from a behavior-based prior, indicating that the decoupled flows bring gains beyond an informative prior alone.
\end{itemize}

\begin{table}[t]
    \centering
    \caption{Ablation study on Beauty and Steam (\%). ``N@$k$'' abbreviates NDCG@$k$.}
    \label{tab:ablation}
    \resizebox{\columnwidth}{!}{\begin{tabular}{lcccc}
        \toprule
        \textbf{Variant} & \textbf{HR@10} & \textbf{HR@20} & \textbf{N@10} & \textbf{N@20} \\
        \midrule
        \multicolumn{5}{c}{\textit{Beauty}} \\
        \midrule
        w/o Personalized Prior & 8.2105 & 11.5532 & 4.9015 & 5.7621 \\
        Single Flow (Instant Only) & 8.4056 & 11.7201 & 5.0234 & 5.8512 \\
        \textbf{\ours} & \textbf{8.5521} & \textbf{11.8431} & \textbf{5.1123} & \textbf{5.9455} \\
        \midrule
        \multicolumn{5}{c}{\textit{Steam}} \\
        \midrule
        w/o Personalized Prior & 10.3522 & 16.2018 & 5.3044 & 6.8012 \\
        Single Flow (Instant Only) & 10.6015 & 16.5033 & 5.5037 & 6.9851 \\
        \textbf{\ours} & \textbf{10.7412} & \textbf{16.9814} & \textbf{5.6214} & \textbf{7.1002} \\
        \bottomrule
    \end{tabular}}
\end{table}

\subsection{Ablation Study}
To validate the key components of \ours, we conduct an ablation study on Beauty and Steam with two variants: (1) \textbf{w/o Personalized Prior}, which replaces the personalized priors with a standard Gaussian distribution, forcing the model to generate items from uninformative noise; and (2) \textbf{Single Flow (Instant Only)}, which removes the Global Preference Flow and relies solely on the Instant Interest Flow. Table~\ref{tab:ablation} reports the results.

Both components are essential to the performance of \ours on both datasets.
Removing the personalized prior causes the largest degradation, bringing performance down to the level of the flow-based baselines FlowRec and FMRec. This confirms that starting from a Gaussian distribution complicates learning the vector field and hinders the generation of accurate target items, and underscores the importance of initializing the flow from a behavior-aware state that is semantically close to the target.
The Single Flow variant also degrades consistently, indicating that a single vector field is insufficient to capture user dynamics: by retaining only the instant interest flow, the model captures immediate transitions but overlooks the user's stable, long-term preferences.
The full \ours achieves the best results by fusing the global and instant dynamics, balancing historical consistency with immediate context.

\begin{figure}[t]
    \centering
    \includegraphics[width=\columnwidth]{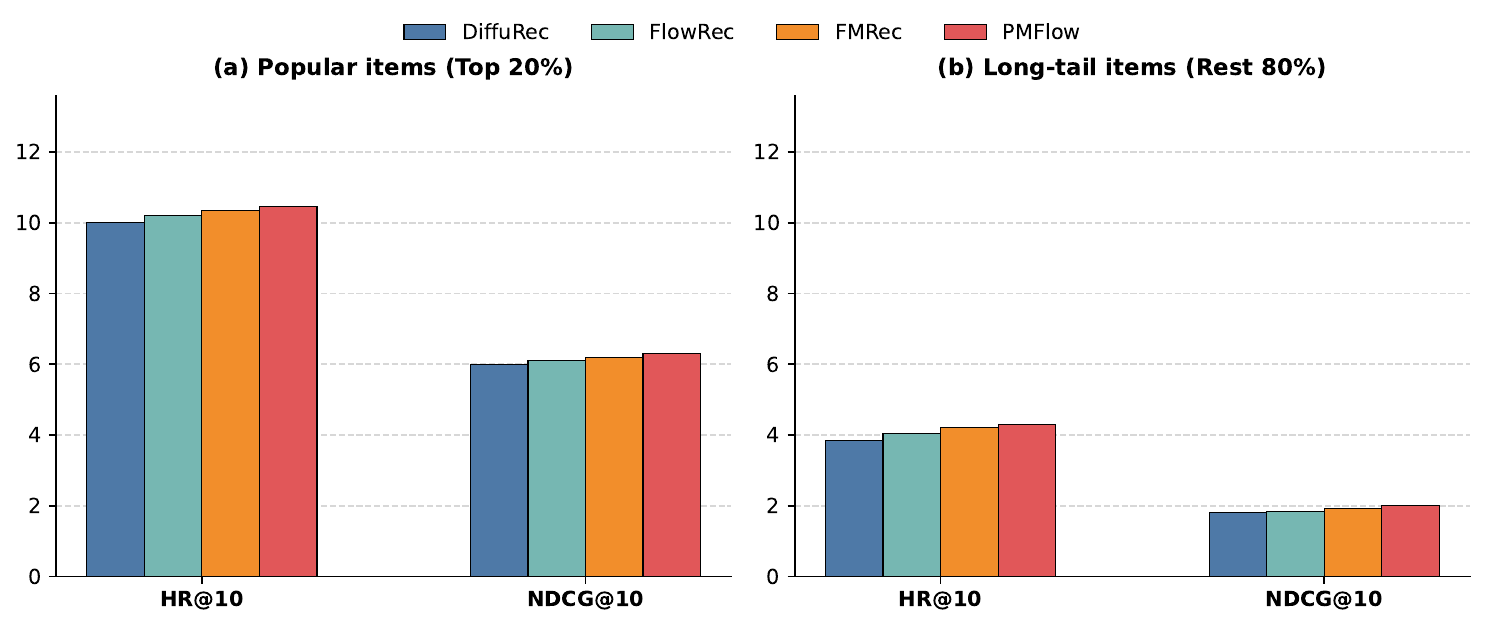}
    \caption{Performance comparison across item popularity groups on Yelp. The top 20\% most interacted items are classified as Popular and the remaining 80\% as Long-tail.}
    \label{fig:popularity}
\end{figure}

\begin{figure}[t]
    \centering
    \includegraphics[width=\columnwidth]{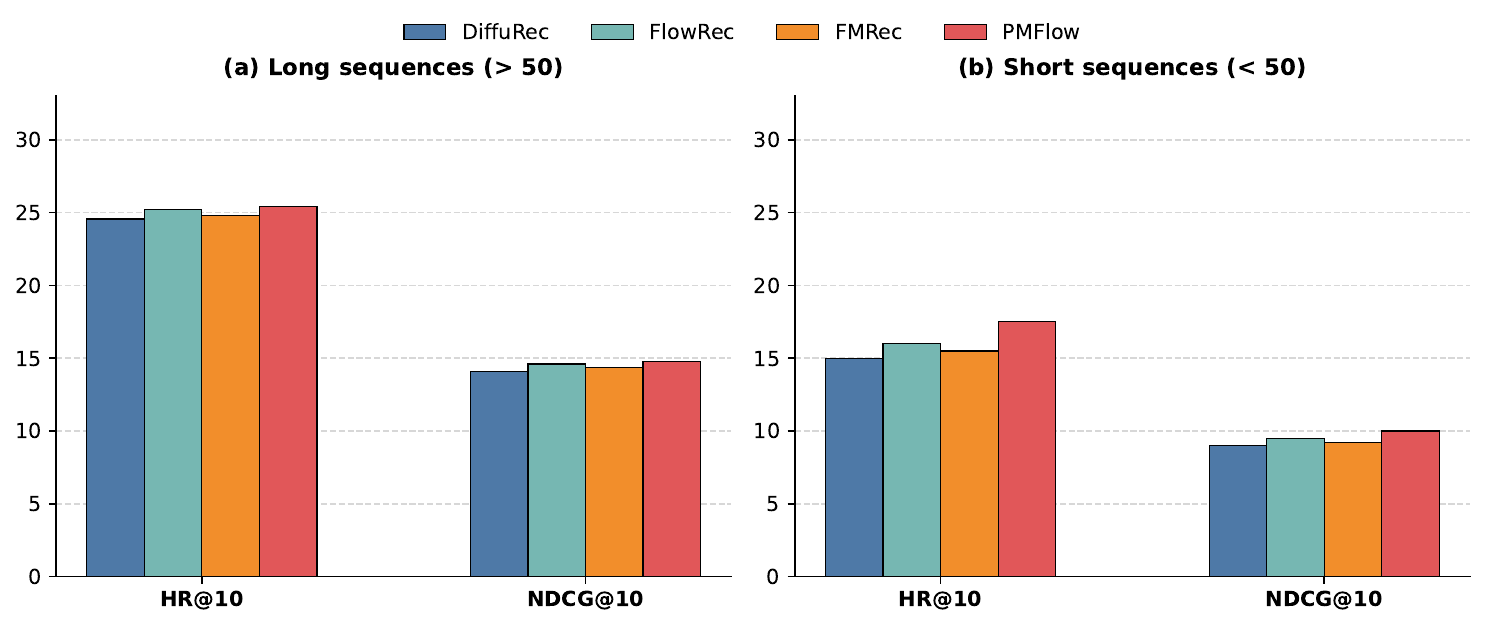}
    \caption{Performance comparison across sequence lengths on MovieLens-1M. Short sequences have length $< 50$ and long sequences have length $\ge 50$.}
    \label{fig:length}
\end{figure}

\subsection{In-depth Analysis}
To further examine the robustness of \ours, we conduct three analyses: (1) performance on long-tail items on the sparse Yelp dataset; (2) performance across sequence lengths on ML-1M, which has the longest average sequence length; and (3) sensitivity to the fusion weight $\lambda$, which balances the Global Preference and Instant Interest flows.

\vspace{3pt}
\noindent \textbf{Impact of Item Popularity.}
We divide the items in Yelp by interaction frequency into ``Popular'' (top 20\%) and ``Long-tail'' (remaining 80\%) groups. As shown in Figure~\ref{fig:popularity}, all models perform comparably on popular items, while the gap widens on long-tail items, where \ours achieves the highest accuracy.
Generative models that start from uninformative Gaussian noise, such as DiffuRec and FMRec, find it harder to reach the correct item embedding when interaction data are scarce.
In contrast, the personalized prior of \ours initializes the flow with a representation derived directly from the user's history. Starting from this behavior-aware state simplifies the trajectory to the target item and alleviates the sparsity issues associated with tail items.

\vspace{3pt}
\noindent \textbf{Impact of Sequence Length.}
We split the users of MovieLens-1M into ``Short'' (length $< 50$) and ``Long'' (length $\ge 50$) sequences. As shown in Figure~\ref{fig:length}, \ours outperforms the baselines in both groups, validating the multi-flow architecture.
For short sequences, the Instant Interest Flow lets the model quickly adapt to recent interactions and capture immediate shifts in intent.
For long sequences, where baselines often suffer from accumulated noise or difficulty retaining long-term dependencies, the Global Preference Flow extracts stable user tastes from the entire history.
By decoupling the two dynamics, \ours stays responsive to new interests without losing track of the user's long-term profile.

\begin{figure}[t]
    \centering
    \includegraphics[width=\columnwidth]{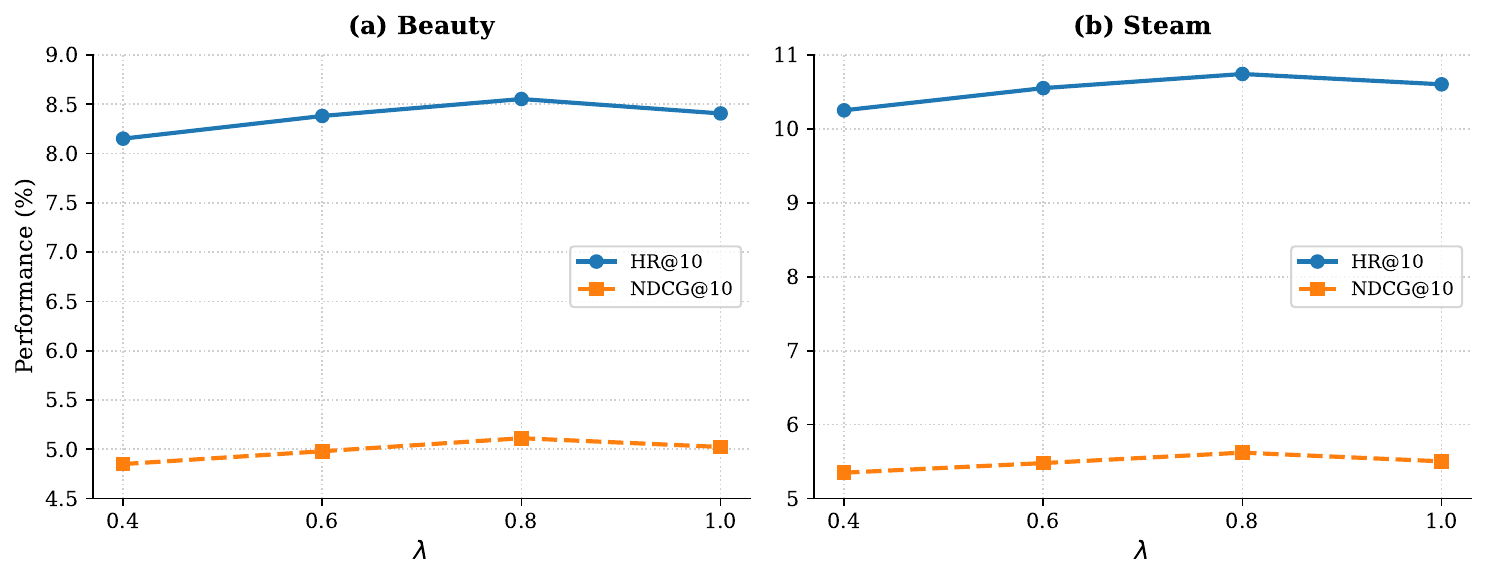}
    \caption{Sensitivity of \ours to the fusion weight $\lambda$ on Beauty and Steam. $\lambda=1$ uses only the Instant Interest Flow.}
    \label{fig:hyper_lambda}
\end{figure}

\vspace{3pt}
\noindent \textbf{Impact of Fusion Weight $\lambda$.}
The fusion weight $\lambda$ in Equation~\ref{eq:fusion} controls the balance between the Global Preference Flow and the Instant Interest Flow. We vary $\lambda$ from $0.4$ to $1.0$ on Beauty and Steam (Figure~\ref{fig:hyper_lambda}).
Performance first improves as $\lambda$ increases and peaks at $\lambda=0.8$, suggesting that while immediate context, captured by the Instant Interest Flow, is the primary driver of sequential recommendation, the stable long-term profile captured by the Global Preference Flow remains necessary to guide the prediction.
At $\lambda=1.0$, the model relies solely on instant interests and reduces to the single-flow variant; the resulting drop confirms that ignoring historical consistency is suboptimal.
A fusion weight of $0.8$ therefore lets \ours prioritize recent interactions while retaining the stability of long-term preferences.

\section{Related Work}

\subsection{Sequential Recommendation}
Sequential recommendation models how user preferences evolve over time from ordered interaction sequences. Early neural approaches relied on recurrent architectures~\cite{hochreiter1997long, chung2014empirical} and attention mechanisms~\cite{vaswani2017attention} to capture temporal dependencies in user behavior. Representative methods based on RNNs and recurrent state-space models~\cite{hidasi2015session, liu2024mamba4rec, yue2024linear} and Transformers such as SASRec~\cite{kang2018self} and BERT4Rec~\cite{sun2019bert4rec} encode historical interactions into latent representations for next-item prediction, establishing effective paradigms for context-aware recommendation. Another line of work explicitly models long- and short-term interests~\cite{sun2020go, zheng2022disentangling}, typically by disentangling them in the representation of a discriminative model; \ours instead decouples them at the level of generative flows.

To move beyond point-wise representations of user intent, probabilistic generative models have been increasingly explored for recommendation. Early work based on Variational Autoencoders~\cite{kingma2013auto, xie2021adversarial} models user preferences as latent distributions, improving robustness and diversity under sparse feedback and showing that generative formulations naturally capture uncertainty and multiple latent factors in user behavior.
More recently, diffusion-based models~\cite{lin2024survey, liu2024preference, xie2024bridging, lin2025diffusion} have shown strong performance in sequential recommendation by formulating next-item prediction as denoising generation~\cite{ho2020denoising}. Representative methods such as DiffuRec~\cite{li2023diffurec} and DreamRec~\cite{yang2024generate} iteratively refine generations conditioned on the user history to model complex preference distributions. However, their stochastic sampling typically requires many generation steps~\cite{song2020score}, motivating more efficient continuous generative frameworks.

\subsection{Flow Matching for Recommendation}
Flow matching~\cite{lipman2022flow, albergo2022building, liu2022flow, tong2023improving} offers a deterministic alternative to diffusion by learning continuous probability paths defined by ODEs~\cite{chen2018neural}. Instead of simulating stochastic noising processes, it directly learns vector fields that move samples from a source distribution to a target distribution; constraining the transport paths to straight lines makes them easier to learn and reduces the number of sampling steps at inference.

Recent work has begun to apply flow matching to recommender systems. FlowCF~\cite{liu2025flowcf} first studied flow matching for collaborative filtering, showing that deterministic transport can effectively model user preference distributions. In sequential recommendation, FlowRec~\cite{li2025preference} and FMRec~\cite{liu2025flow} use flow matching to generate next-item embeddings, matching or surpassing diffusion-based methods at lower inference cost, which highlights the value of efficiency and stability in real-world recommender systems. GMFlowRec~\cite{ye2025gaussian} further introduces Gaussian mixture flow matching~\cite{chen2025gaussian} for multi-domain sequential recommendation. Unlike these single-flow approaches, \ours starts from personalized priors and decouples generation into multiple flows.

\section{Conclusion}
In this paper, we proposed \ours, a personalized multi-flow matching framework that addresses two limitations of generative sequential recommenders: uninformative noise initialization and the entanglement of conflicting user dynamics.
The Personalized Prior initializes generation directly from the user's history, avoiding the inefficiency of starting from random noise.
The Multi-Flow Architecture decouples the dual preference dynamics into a Global Preference Flow and an Instant Interest Flow, balancing stable long-term preferences with dynamic short-term interests.
Extensive experiments on four benchmark datasets show that \ours consistently outperforms state-of-the-art baselines.
Future directions include learning the fusion weight adaptively per user and extending the framework to more than two preference dynamics.

\bibliographystyle{ACM-Reference-Format}
\balance
\bibliography{ref}

\end{document}